\documentclass[11pt,letterpaper]{article}
\usepackage[T1]{fontenc}
\usepackage{lmodern}
\usepackage[margin=1.1in]{geometry}
\usepackage{amsmath,amssymb,amsthm,mathtools}
\usepackage{enumitem}
\usepackage{tikz}
\usepackage[authoryear,round]{natbib}
\usepackage[hidelinks]{hyperref}
\numberwithin{equation}{section}
\theoremstyle{plain}
\newtheorem{theorem}{Theorem}
\newtheorem{proposition}{Proposition}
\newtheorem{lemma}{Lemma}
\newtheorem{corollary}{Corollary}
\theoremstyle{definition}
\newtheorem{example}{Example}
\newtheorem{remark}{Remark}
\newcommand{\aN}{a^N}
\newcommand{\aS}{a^*}
\newcommand{\pN}{\pi^N}

\title{A Comment on ``Revision Games'' by Kamada and Kandori}
\author{Sho Mikami\thanks{I am grateful to Michihiro Kandori and Yuichiro Kamada for helpful discussions and comments. All remaining errors are my own.}\\[3pt]\small Graduate School of Economics, The University of Tokyo\\\small \href{mailto:mikami-sho910@g.ecc.u-tokyo.ac.jp}{\nolinkurl{mikami-sho910@g.ecc.u-tokyo.ac.jp}}}
\date{}
\hypersetup{pdftitle={A Comment on “Revision Games” by Kamada and Kandori},pdfauthor={Sho Mikami},pdfkeywords={Revision games, Cooperation, Finite-time condition, Trigger strategies}}

\begin{document}
\maketitle

\begin{abstract}
\citet{KamadaKandori2020} establish the finite-time condition (FTC) as a necessary and sufficient condition for cooperation in revision games under Assumptions A1--A6. We provide a counterexample to this result, showing that FTC alone is not sufficient for cooperation. We then derive a general characterization of the possibility of cooperation under Assumptions A1--A4 alone. As a corollary, we show that under A1--A6, cooperation is sustainable if and only if FTC holds and the maximal deviation gain is right-continuous at the Nash action. Finally, we discuss new economic implications of our generalized characterization.
\end{abstract}


\section{Introduction}
\label{sec:introduction}

In the revision games of \citet{KamadaKandori2020}, players prepare actions for a symmetric component game and can revise them at random opportunities before a deadline. The possibility of future revision allows players to sustain cooperation by threatening to punish deviations. \citet[Theorem~2]{KamadaKandori2020} show that such cooperation is possible if and only if a condition they call the finite-time condition (FTC) holds.

In this paper, we show that FTC is not sufficient under their Assumptions A1--A6. We construct an explicit counterexample in which FTC holds but cooperation is not possible: the only trigger-strategy equilibrium plan is the Nash plan. We then establish a generalized characterization of the possibility of cooperation under Assumptions A1--A4 alone, dispensing with the differentiability and Lipschitz continuity requirements in A5 and A6. We also characterize the optimal trigger-strategy equilibrium plan under these weaker assumptions. As a corollary, we obtain a corrected characterization under the original Assumptions A1--A6: cooperation is sustainable if and only if FTC holds and the maximal deviation gain is continuous at the Nash action from the cooperative side.

The two conditions play distinct roles, and neither can be dropped. Near the deadline, players have little opportunity to punish deviations, so even if cooperation is possible, only a small degree of cooperation can be sustained. If even an arbitrarily small degree of cooperation generates a deviation gain bounded away from zero, however, no cooperation can be sustained near the deadline. Moreover, without cooperation near the deadline, the prospect of losing that cooperation cannot deter deviations at earlier dates. Cooperation therefore never gets started. Right continuity of the deviation gain at the Nash action rules out a positive lower bound on the temptation to deviate. FTC then determines whether cooperative incentives are strong enough to generate a nontrivial cooperative path within finite time.

The omission of the right-continuity condition can be traced to Step~1 of the proof of Proposition~5 of \citet[p.~1624]{KamadaKandori2020}, where Berge's maximum theorem is invoked to establish continuity of the maximal deviation gain. However, Assumption~A3 requires continuity of the payoff function and pointwise existence of best replies, but does not require compactness of the action space. Thus, the conditions for applying the maximum theorem are not guaranteed. This gap is substantive: as we show in Section~\ref{sec:plateaus}, Proposition~5 admits a counterexample. On the other hand, Assumption~A5, introduced subsequently, requires the maximal deviation gain to be differentiable at every point between the Nash action and the efficient action, including the efficient action but excluding the Nash action. Continuity away from the Nash action is therefore guaranteed on this interval. Right continuity at the Nash action, however, is still not guaranteed.

To derive the generalized characterization, we take a different approach from that of \citet{KamadaKandori2020}. They analyze how the action prescribed by the optimal plan changes with the remaining time. In contrast, we analyze how the upper bound on the deviation gain that can be deterred by future punishment changes with the remaining time. We construct the optimal plan by choosing, at each time, the most cooperative action that can be sustained under this bound. This approach allows us to characterize the possibility of cooperation and the optimal plan without assuming continuity or differentiability of the deviation gain. In Appendix~\ref{app:repairs}, we also use this approach to provide corrected proofs of Lemma~2 and Theorem~1.

The generalized characterization has a new economic implication for the optimal plan. When the deviation gain jumps upward at an intermediate cooperative action, even if the incentive constraint holds strictly at that action, it may not be possible to increase the degree of cooperation by even an arbitrarily small amount. If cooperation is sustainable and the horizon is sufficiently long, the optimal plan therefore remains at that action for a positive length of time, even though the deviation gain that can be deterred increases with the remaining time. The degree of cooperation increases again only when the higher deviation gain associated with a further increase in cooperation can be deterred. In Section~\ref{sec:plateaus}, we characterize when such a plateau arises and derive its length. This result also explains why the binding incentive constraint asserted in Proposition~5 need not hold in general.

\section{Setup}
\label{sec:setup}

We use the notation of \citet{KamadaKandori2020}. Two players have a common action space $A\subseteq\mathbb R$, an interval. Let $\pi_i:A\times A\to\mathbb R$ be the payoff function of player $i$, where the first and second arguments are the actions of players~1 and~2, respectively. The game is symmetric, so $\pi_1(a,b)=\pi_2(b,a)$ for all $a,b\in A$. Define
\begin{equation}\label{eq:pi-d}
\pi(a)=\pi_1(a,a)=\pi_2(a,a),\qquad
 d(a)=\max_{b\in A}\pi_1(b,a)-\pi(a).
\end{equation}
Under A1, $\aN$ is the unique symmetric Nash action and $\aS$ is the distinct unique maximizer of $\pi$. Write $\pN=\pi(\aN)$. We concentrate on $\aN<\aS$, as does the original statement of Theorem~2; the other ordering is symmetric.

Over a horizon $T>0$, revision opportunities arrive according to a Poisson process with rate $\lambda>0$; time $t\in[0,T]$ denotes the time remaining until the deadline, so a revision opportunity at remaining time $t$ occurs at calendar time $-t$. The original paper defines $X$ as the set of all maps $x:[0,T]\to A$ for which $\pi\circ x$ is measurable (so $x$ itself need not be measurable).
The expected payoff of a plan $x\in X$ is
\begin{equation}\label{eq:V}
V(x)=e^{-\lambda T}\pi(x(T))
+\int_0^T\pi(x(t))\lambda e^{-\lambda t}\,dt.
\end{equation}
A symmetric trigger-strategy plan is an equilibrium precisely when, for every $t\in[0,T]$,
\begin{equation}\label{eq:IC}
d(x(t))e^{-\lambda t}
\le\int_0^t[\pi(x(s))-\pN]\lambda e^{-\lambda s}\,ds.
\end{equation}
We retain $X^*$ for the set of plans satisfying \eqref{eq:IC}, and $X^{**}$ for the plans in $X^*$ taking values in $[\aN,\aS]$ at every time. A trigger-strategy equilibrium plan $x\in X^*$ sustains cooperation if there exists $t\in[0,T]$ such that $\pi(x(t))>\pN$.

We now summarize Assumptions A1--A6 of \citet{KamadaKandori2020}. Assumption A1 requires the unique symmetric Nash action and unique efficient symmetric action described above. A2 states that $\pi$ is strictly increasing for $a<\aS$. A3 requires continuity of $\pi_1$ and attainment of the maximum in \eqref{eq:pi-d} for every opponent action. A4 states that $d$ is strictly increasing on $[\aN,\aS]$ and nondecreasing above $\aS$. A5 requires $d$ to be differentiable at each $a\in(\aN,\aS]$, with $d'(a)>0$. Right differentiability at $\aN$ is not required. A6 requires
\begin{equation}\label{eq:f}
f(a)=\lambda\frac{d(a)+\pi(a)-\pN}{d'(a)}
\end{equation}
to be Lipschitz continuous on $[\aN+\varepsilon,\aS]$ for each $\varepsilon>0$ for which that interval is nonempty. FTC is
\begin{equation}\label{eq:FTC}
\lim_{a\downarrow\aN}\int_a^{\aS}\frac{du}{f(u)}<\infty.
\end{equation}
None of Assumptions A1--A6 requires the action space $A$ to be compact.

For use throughout the paper, fix any equilibrium plan $x\in X^*$ and define
\begin{equation}\label{eq:H}
H(t)=e^{\lambda t}
\int_0^t[\pi(x(s))-\pN]\lambda e^{-\lambda s}\,ds.
\end{equation}
Thus \eqref{eq:IC} is equivalent to $d(x(t))\le H(t)$. The function $H$ is well-defined and absolutely continuous.\footnote{By A1, $\pi(x(s))\le\pi(\aS)$ for every $s$, so the positive part of the weighted integrand is integrable. At $t=T$, the incentive constraint bounds the integral below by the finite number $d(x(T))e^{-\lambda T}$; A3 ensures that $d(x(T))$ is finite. The negative part is therefore integrable as well. Since $\lambda e^{-\lambda s}$ is bounded above and away from zero on $[0,T]$, $\pi\circ x$ is integrable. Hence the indefinite integral in \eqref{eq:H} is absolutely continuous, and so is its product with $e^{\lambda t}$.} We have $H(0)=0$ and
\begin{equation}\label{eq:Hprime}
H'(t)=\lambda\bigl[H(t)+\pi(x(t))-\pN\bigr]
\end{equation}
for almost every $t\in[0,T]$. The incentive constraint also gives $H(t)\ge d(x(t))\ge0$ at every time.

\section{A counterexample to Theorem 2}
\label{sec:example}

In this section, we present a counterexample to Theorem~2 of \citet{KamadaKandori2020}. The key to the construction is to design the payoff function so that the best reply escapes to infinity as the opponent's action approaches the Nash action. This makes the maximal deviation gain discontinuous at the Nash action even though the payoff function itself is continuous. Moreover, the game satisfies Assumptions~A1--A6 and FTC.

\begin{proposition}\label{prop:example}
There is a symmetric two-player game with $A=\mathbb R$ satisfying A1--A6 and FTC, but the only trigger-strategy equilibrium plan for any $T>0$ is $x(t)=\aN$ at every $t$.
\end{proposition}

\begin{proof}
Fix $\lambda=1$ and define
\begin{equation}\label{eq:example-payoff}
\pi_1(b,a)=2a+1-(1+b^2)[1-a(b-a)]^2.
\end{equation}
The symmetric payoff is
\begin{equation}\label{eq:diag}
\pi(a)=2a-a^2,
\end{equation}
so $\aS=1$, uniquely, and $\pi$ is strictly increasing below~$1$. When $a=0$, $\pi_1(b,0)=-b^2$ is uniquely maximized at $b=0$. When $a\ne0$, we have $\pi_1(b,a)\le2a+1$, with equality only at $b=a+1/a$. Thus all best replies exist and are unique, and
\begin{equation}\label{eq:br-d}
\operatorname*{arg\,max}_{b\in\mathbb R}\pi_1(b,a)
=\begin{cases}0,&a=0,\\a+1/a,&a\ne0,\end{cases}
\qquad
 d(a)=\begin{cases}0,&a=0,\\1+a^2,&a\ne0.\end{cases}
\end{equation}
Hence $\aN=0$ is the unique symmetric Nash action. A1--A4 follow immediately; in particular, $d$ is strictly increasing on $[0,1]$ and nondecreasing above~$1$.

On $(0,1]$,
\[
d'(a)=2a>0,\qquad
f(a)=\frac{1+a^2+2a-a^2}{2a}=1+\frac{1}{2a}.
\]
Thus A5 holds, and $f$ is Lipschitz on every $[\varepsilon,1]$ with $\varepsilon>0$, establishing A6. FTC nevertheless holds:
\begin{equation}\label{eq:FTCvalue}
\int_0^1\frac{da}{f(a)}
=\int_0^1\frac{2a}{1+2a}\,da
=1-\frac12\log3<\infty.
\end{equation}

To show that no cooperative equilibrium exists, take any trigger-strategy equilibrium plan $x\in X^*$ and let $H$ be defined by \eqref{eq:H}. By the preceding argument, $H$ is continuous, $H(0)=0$, and $0\le d(x(t))\le H(t)$ for every $t$. Equation~\eqref{eq:br-d} gives $d(a)\ge1$ whenever $a\ne0$, so $H(t)<1$ implies $x(t)=0$. If $H$ reached $1$, let $t_0$ be the first such time. Then $x(s)=0$ for every $s<t_0$, whence $H(t_0)=0$, a contradiction. Therefore $H(t)<1$ at all times and $x(t)=0$ for all $t\in[0,T]$. This plan has payoff $\pN=0$ and does not sustain cooperation, in contradiction with the sufficiency direction of the original Theorem~2.
\end{proof}

\section{A generalized characterization of cooperation}
\label{sec:criterion}

In this section, we establish a necessary and sufficient condition for cooperation under Assumptions~A1--A4 alone. We then obtain a corrected version of Theorem~2 of \citet{KamadaKandori2020} as a corollary.

For any $h\ge0$, define
\begin{equation}\label{eq:q}
q(h)=\max\{a\in[\aN,\aS]:d(a)\le h\}.
\end{equation}
Thus $q(h)$ is the most cooperative action in $[\aN,\aS]$ that can be sustained when a deviation gain of at most $h$ can be deterred. Even though $d$ need not be continuous, $q$ is well-defined and continuous.

\begin{lemma}\label{lem:q}
Under A1--A4, the maximum in \eqref{eq:q} exists for every $h\ge0$, and $q$ is continuous and nondecreasing. Moreover, for every $a\in A$ with $d(a)\le h$,
\begin{equation}\label{eq:payoffbound}
\pi(a)\le\pi(q(h)),
\end{equation}
with strict inequality whenever $a\notin[\aN,\aS]$.
\end{lemma}
\begin{proof}
By A3, $d$ is the pointwise supremum of the continuous functions $a\mapsto\pi_1(b,a)-\pi(a)$, indexed by $b\in A$. Hence $d$ is lower semicontinuous. Since $d(\aN)=0$, the set in \eqref{eq:q} is a nonempty closed subset of the compact interval $[\aN,\aS]$, so its maximum exists. The set expands as $h$ increases, so $q$ is nondecreasing. Also $q(0)=\aN$ by A1, and $q(h)=\aS$ whenever $h\ge d(\aS)$.

To show continuity, take any sequence $h_n\ge0$ converging to $h\ge0$. By compactness and lower semicontinuity of $d$, every accumulation point of $q(h_n)$ satisfies $d(a)\le h$ and therefore is at most $q(h)$. Thus $\limsup_n q(h_n)\le q(h)$. On the other hand, for every $a\in[\aN,q(h))$, A4 gives $d(a)<d(q(h))\le h$. Hence $d(a)\le h_n$ for all sufficiently large $n$, implying $q(h_n)\ge a$. Letting $a$ increase to $q(h)$ gives $\liminf_n q(h_n)\ge q(h)$; if $q(h)=\aN$, the same inequality follows from $q(h_n)\ge\aN$. This proves continuity.

Finally, suppose $d(a)\le h$. If $a\in[\aN,\aS]$, the definition of $q$ gives $a\le q(h)$, so \eqref{eq:payoffbound} follows from A1 and A2. If $a<\aN$, A2 gives $\pi(a)<\pN\le\pi(q(h))$. If $a>\aS$, then $d(a)\ge d(\aS)$. Indeed, by lower semicontinuity, $d(\aS)\le\liminf_{u\downarrow\aS}d(u)$, and A4 bounds this limit above by $d(a)$. Thus $h\ge d(\aS)$ and $q(h)=\aS$, so $\pi(a)<\pi(q(h))$ by the unique maximality of $\aS$ in A1. This establishes the remaining claims.
\end{proof}

For any equilibrium plan $x$, the incentive constraint gives $d(x(t))\le H(t)$, where $H$ is defined by \eqref{eq:H}. Applying Lemma~\ref{lem:q} gives $\pi(x(t))\le\pi(q(H(t)))$. It follows from \eqref{eq:Hprime} that
\begin{equation}\label{eq:Hbound}
H'(t)\le\lambda[H(t)+\pi(q(H(t)))-\pN]
\end{equation}
for almost every $t$. If the plan prescribes $q(H(t))$ at every time, the inequality becomes an equality. This suggests that the fastest possible increase in the deviation gain that can be deterred is described by the differential equation
\begin{equation}\label{eq:hode}
h'(t)=\lambda[h(t)+\pi(q(h(t)))-\pN].
\end{equation}
In contrast to the original differential equation $x'=f(x)$, this equation does not require differentiability of $d$.

Define the generalized finite-time condition (GFTC) by
\begin{equation}\label{eq:GFTC}
\lim_{\varepsilon\downarrow0}\int_\varepsilon^{d(\aS)}
\frac{dh}{h+\pi(q(h))-\pN}<\infty.
\end{equation}
We also define
\begin{equation}\label{eq:tau}
\tau(h)=\frac1\lambda\int_0^h
\frac{du}{u+\pi(q(u))-\pN}\qquad(h>0),
\end{equation}
with $\tau(0)=0$. If GFTC holds, $\tau(h)$ will be the earliest remaining time at which the deviation gain $h$ can be deterred.

\begin{theorem}\label{thm:main}
Suppose A1--A4 hold. For every $T>0$, a trigger-strategy equilibrium plan sustaining cooperation exists if and only if GFTC, \eqref{eq:GFTC}, holds.

If GFTC holds, the plan
\begin{equation}\label{eq:optimalplan}
\bar x(t)=q(h(t)),\qquad \tau(h(t))=t,
\end{equation}
is a continuous equilibrium plan and sustains cooperation for every $t>0$. It satisfies $\pi(\bar x(t))\ge\pi(x(t))$ at every time for every $x\in X^*$. In particular, it is optimal and is the unique continuous optimal plan. If GFTC fails, the Nash plan is the only equilibrium plan.
\end{theorem}

\begin{proof}
We first establish a time bound for any equilibrium plan, whether or not GFTC holds. Let $x\in X^*$ and suppose $H(t)>0$ at some time $t\in(0,T]$. For any $\varepsilon\in(0,H(t))$, let $s_\varepsilon$ be the last time in $[0,t]$ at which $H=\varepsilon$. Such a time exists by continuity and $H(0)=0$. Then $H\ge\varepsilon$ throughout $[s_\varepsilon,t]$. By Lemma~\ref{lem:q} and A3, the function $u\mapsto u+\pi(q(u))-\pN$ is continuous and is at least $u$ for every $u\ge0$. Hence its reciprocal is continuous on every compact subinterval of $(0,\infty)$. Applying the chain rule to the absolutely continuous path $H$ and using \eqref{eq:Hbound}, we obtain
\[
\int_\varepsilon^{H(t)}
\frac{du}{u+\pi(q(u))-\pN}
=\int_{s_\varepsilon}^t
\frac{H'(s)}{H(s)+\pi(q(H(s)))-\pN}\,ds
\le\lambda(t-s_\varepsilon)\le\lambda t.
\]
The equality does not require $H$ to be monotone. Letting $\varepsilon\downarrow0$ gives
\begin{equation}\label{eq:timebound}
\tau(H(t))\le t<\infty.
\end{equation}
If $H(t)<d(\aS)$, the remaining integral from $H(t)$ to $d(\aS)$ is finite because its integrand is continuous on that compact interval. If $H(t)\ge d(\aS)$, the integral in \eqref{eq:GFTC} is bounded above by the one in \eqref{eq:tau}, multiplied by $\lambda$. Hence $H(t)>0$ implies GFTC. If an equilibrium plan sustains cooperation at some time, its action differs from $\aN$ at that time, so A1 gives a strictly positive deviation gain and the incentive constraint gives $H(t)>0$. Cooperation therefore requires GFTC. If GFTC fails, $H$ cannot be positive at any time; then $H=0$ and the incentive constraint gives $d(x(t))=0$, so $x(t)=\aN$ at every time.

Now suppose GFTC holds. Since the integrand in \eqref{eq:tau} is continuous and positive away from zero, $\tau$ is finite, continuous and strictly increasing on $[0,\infty)$. Moreover, $q(u)=\aS$ for $u\ge d(\aS)$, so $\tau(h)\to\infty$ as $h\to\infty$. Thus there is a unique continuous strictly increasing function $h:[0,\infty)\to[0,\infty)$ satisfying $\tau(h(t))=t$, with $h(0)=0$. Inverse differentiation gives \eqref{eq:hode} for $t>0$. Define $\bar x(t)=q(h(t))$, restricting the plan to $[0,T]$. The plan is continuous by Lemma~\ref{lem:q}. Multiplying \eqref{eq:hode} by $e^{-\lambda t}$ and rearranging gives
\[
\frac{d}{dt}\bigl[e^{-\lambda t}h(t)\bigr]
=\lambda e^{-\lambda t}[\pi(\bar x(t))-\pN].
\]
Integrating from a positive time to $t$ and then letting the lower endpoint decrease to zero gives
\begin{equation}\label{eq:optimalH}
h(t)e^{-\lambda t}
=\int_0^t[\pi(\bar x(s))-\pN]\lambda e^{-\lambda s}\,ds,
\end{equation}
where we used continuity of $h$ at zero and boundedness of $\pi$ on $[\aN,\aS]$. Since $d(\bar x(t))\le h(t)$ by \eqref{eq:q}, the plan satisfies \eqref{eq:IC} at every time. It also sustains cooperation for every $t>0$. Indeed, if $q(u)=\aN$ for any $u>0$, monotonicity of $q$ would give $q(v)=\aN$ for every $v\in[0,u]$, and $\tau(u)=\lambda^{-1}\int_0^u dv/v=\infty$, contrary to GFTC. Therefore $q(h(t))>\aN$ for every $t>0$.

Finally, for any equilibrium plan $x$, \eqref{eq:timebound} and the strict increase of $\tau$ give $H(t)\le h(t)$ whenever $H(t)>0$; the same inequality is immediate if $H(t)=0$. Lemma~\ref{lem:q} and the monotonicity of $q$ and of $\pi$ on $[\aN,\aS]$ give
\[
\pi(x(t))\le\pi(q(H(t)))\le\pi(q(h(t)))=\pi(\bar x(t))
\]
at every time. The pointwise payoff comparison applies both at $T$ and under the integral in \eqref{eq:V}, proving optimality. If another equilibrium plan is optimal, the nonnegative payoff difference must be zero almost everywhere and at $T$. At any time when the payoffs agree, the strict inequality in Lemma~\ref{lem:q} rules out an action outside $[\aN,\aS]$; strict increase of $\pi$ on that interval then implies equality of actions. Thus every optimal plan agrees with $\bar x$ almost everywhere and at $T$, and any continuous optimal plan agrees with it everywhere. This proves the theorem.
\end{proof}

We now derive the corrected characterization under the original Assumptions~A1--A6. Since A4 makes $d$ increasing on $[\aN,\aS]$ and $d$ is nonnegative, the right-hand limit
\begin{equation}\label{eq:L}
L=\lim_{a\downarrow\aN,\ a>\aN}d(a)
\end{equation}
exists and is nonnegative. Since $d(\aN)=0$, right continuity of $d$ at the Nash action is equivalent to $L=0$.

\begin{corollary}\label{cor:criterion}
Suppose A1--A6 hold. For every $T>0$, the following are equivalent:
\begin{enumerate}[label=(\roman*)]
\item A trigger-strategy equilibrium plan sustaining cooperation exists.
\item $L=0$ and FTC, \eqref{eq:FTC}, holds.
\end{enumerate}
If $L>0$, FTC holds automatically, but the Nash plan is the only equilibrium plan.
\end{corollary}
\begin{proof}
For $0\le h<L$, \eqref{eq:q} gives $q(h)=\aN$. On $(L,d(\aS)]$, $q$ is the inverse of the restriction of $d$ to $(\aN,\aS]$: A4 and A5 make $d$ continuous and strictly increasing there, with range $(L,d(\aS)]$. On compact subintervals of $(\aN,\aS]$, $f$ is continuous and positive by A2 and A4--A6. The identity $d'=\lambda(d+\pi-\pN)/f$ then makes $d'$ continuous there. Changing variables $h=d(a)$ on $[\aN+\varepsilon,\aS]$ and letting $\varepsilon\downarrow0$ yields
\begin{equation}\label{eq:decomposition}
\begin{split}
\tau(d(\aS))={}&\frac1\lambda\int_0^L\frac{dh}{h}\\
&+\frac1\lambda\int_{\aN}^{\aS}
\frac{d'(a)}{d(a)+\pi(a)-\pN}\,da\\
={}&\frac1\lambda\int_0^L\frac{dh}{h}
+\int_{\aN}^{\aS}\frac{da}{f(a)}.
\end{split}
\end{equation}
All integrands are nonnegative, so this equality holds also when an integral diverges; the first term is zero by convention if $L=0$. If $L>0$, the first term is infinite. Thus GFTC holds if and only if $L=0$ and FTC holds, and the equivalence follows from Theorem~\ref{thm:main}.

If $L>0$, the second term in \eqref{eq:decomposition} is nevertheless finite. Indeed, since $\pi(q(h))\ge\pN$,
\[
\int_{\aN}^{\aS}\frac{da}{f(a)}
=\frac1\lambda\int_L^{d(\aS)}
\frac{dh}{h+\pi(q(h))-\pN}
\le\frac1\lambda\log\frac{d(\aS)}{L}<\infty.
\]
Thus FTC holds automatically, whereas GFTC fails and Theorem~\ref{thm:main} gives the Nash plan as the only equilibrium plan.
\end{proof}

In Section~5.1 of \citet{KamadaKandori2020}, continuity of the deviation gain near the Nash action is assumed to derive a sufficient condition for cooperation. In contrast, Corollary~\ref{cor:criterion} shows that right continuity at the Nash action is itself necessary for cooperation and, together with FTC, constitutes a necessary and sufficient condition under A1--A6.

\section{Economic implications}
\label{sec:economics}

This section interprets the two conditions in Corollary~\ref{cor:criterion} and then uses the generalized characterization to examine how a discontinuity of the deviation gain away from the Nash action affects the optimal plan.

\subsection{Initiation and development of cooperation}

Equation~\eqref{eq:decomposition} separates the time required to reach the efficient action into two parts under A1--A6. The first is the time required to reach the lower limit $L$ of the deviation gain from above the Nash action; the second is the time required to proceed from that level to $d(\aS)$, as measured by the original FTC. The first part is zero if right continuity holds and infinite otherwise. We explain why the two parts correspond to distinct obstacles to cooperation.

In revision games, cooperation is sustained by the threat of losing future cooperation after a deviation. As the deadline approaches, however, the probability of a subsequent revision opportunity decreases, and so does the deviation gain that can be deterred by punishment. Indeed, the incentive constraint and the maximality of $\pi(\aS)$ imply that any equilibrium plan satisfies
\begin{equation}\label{eq:deadline}
d(x(t))\le
[\pi(\aS)-\pN](e^{\lambda t}-1).
\end{equation}
The right-hand side converges to zero as $t\downarrow0$.

If right continuity fails, then
\begin{equation}
d(a)\ge L>0
\end{equation}
for every $a>\aN$. By A2, any cooperative action must satisfy $a>\aN$, so its deviation gain is at least $L$. Yet sufficiently close to the deadline, the upper bound in \eqref{eq:deadline} is below $L$. Hence no cooperative action can satisfy the incentive constraint at such times.

If cooperation is impossible near the deadline, there is no cooperation in that interval whose loss can deter earlier deviations. Cooperation is therefore impossible at still earlier times, and ultimately at every time.

Right continuity removes this obstacle to initiating cooperation. It is, however, only a necessary condition for cooperation. Even if right continuity holds, cooperation may still be impossible if the deviation gain is too large relative to the additional payoff from cooperation. FTC addresses this latter problem. The following examples illustrate the distinct roles of the two conditions.

The linear exchange game of \citet{KamadaKandori2020} illustrates why right continuity alone is not sufficient for cooperation. The action space is $A=[0,1]$, and the payoff function is $\pi_1(b,a)=a-b/2$. The deviation gain and the additional payoff from cooperation are
\[
d(a)=\frac{a}{2},\qquad \pi(a)-\pN=\frac{a}{2}.
\]
Both decrease at the same rate as the degree of cooperation decreases. Although right continuity holds, we have $f(a)=2\lambda a$, so the integral of $1/f$ diverges at zero. FTC fails, and cooperation is impossible.

The linear Cournot model of the same paper illustrates a case in which both right continuity and FTC hold and cooperation is possible. The payoff of firm $i$ is
\[
\pi_i=(a-b(q_i+q_j)-c)q_i,
\]
where $q_i$ is its quantity, $q_j$ is the other firm's quantity, $a>c>0$, and $b>0$. The symmetric Nash and efficient quantities are, respectively,
\[
q^N=\frac{a-c}{3b},\qquad q^*=\frac{a-c}{4b}.
\]
Let $\varepsilon=q^N-q$ be the reduction in quantity from the Nash level. The deviation gain and the additional payoff from cooperation are
\[
d(q^N-\varepsilon)=\frac{9b}{4}\varepsilon^2,
\]
\[
\pi(q^N-\varepsilon)-\pN=\frac{a-c}{3}\varepsilon-2b\varepsilon^2.
\]
Unlike in the linear exchange game, the deviation gain decreases faster than the additional payoff from cooperation as the degree of cooperation approaches zero. Right continuity holds, and, using $\varepsilon$ as the action variable, we obtain
\[
f(\varepsilon)=\frac{\lambda}{18}
\left(\varepsilon+\frac{4(a-c)}{3b}\right).
\]
Thus
\[
\int_0^{\frac{a-c}{12b}}\frac{d\varepsilon}{f(\varepsilon)}
=\frac{18}{\lambda}\log\frac{17}{16}<\infty.
\]
FTC therefore holds, and cooperation is possible.

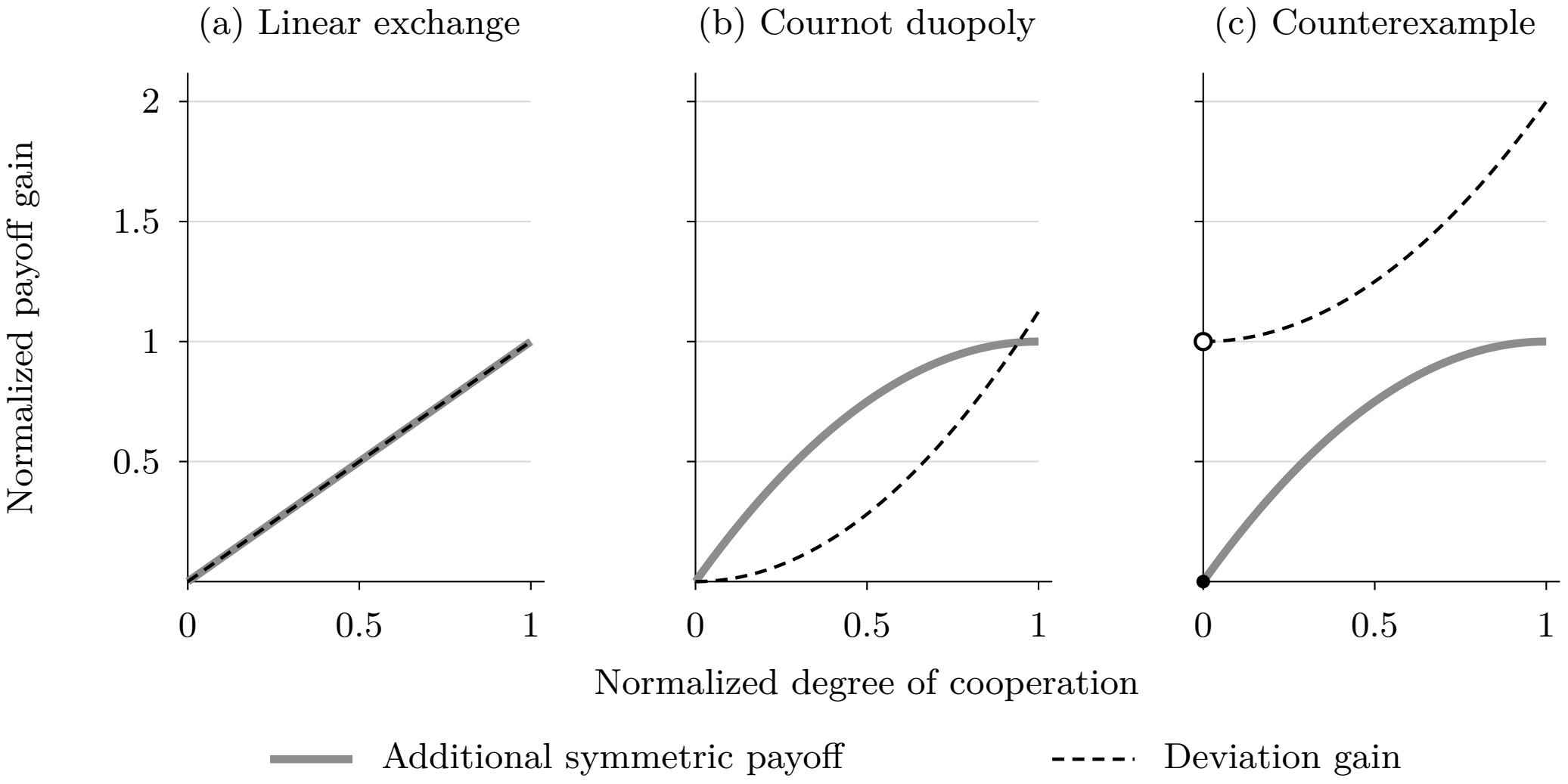
\begin{figure}[htbp]
\centering
\begin{tikzpicture}[x=3cm,y=2.1cm,font=\footnotesize]
  \foreach \offset/\panel in {0/{(a) Linear exchange},1.48/{(b) Cournot duopoly},2.96/{(c) Counterexample}} {
    \begin{scope}[shift={(\offset,0)}]
      \foreach \v in {0.5,1,1.5,2} {
        \draw[black!15] (0,\v)--(1,\v);
        \draw[thin] (-0.025,\v)--(0,\v);
      }
      \draw[thin] (0,2.12)--(0,0)--(1.04,0);
      \foreach \u in {0,0.5,1} {
        \draw[thin] (\u,0)--(\u,-0.035) node[below=2pt] {$\u$};
      }
      \node at (0.5,2.32) {\panel};
    \end{scope}
  }
  \foreach \v in {0.5,1,1.5,2} {\node[left=3pt] at (0,\v) {$\v$};}
  \draw[black!45,line width=2pt] (0,0)--(1,1);
  \draw[black,line width=0.85pt,densely dashed] (0,0)--(1,1);
  \begin{scope}[shift={(1.48,0)}]
    \draw[black!45,line width=2pt] plot[domain=0:1,samples=81] (\x,{2*\x-\x*\x});
    \draw[black,line width=0.85pt,densely dashed] plot[domain=0:1,samples=81] (\x,{9/8*\x*\x});
  \end{scope}
  \begin{scope}[shift={(2.96,0)}]
    \draw[black!45,line width=2pt] plot[domain=0:1,samples=81] (\x,{2*\x-\x*\x});
    \draw[black,line width=0.85pt,densely dashed] plot[domain=0:1,samples=81] (\x,{1+\x*\x});
    \filldraw[fill=white,draw=black,line width=0.8pt] (0,1) circle[radius=2pt];
    \fill[black] (0,0) circle[radius=1.7pt];
  \end{scope}
  \node[rotate=90] at (-0.48,1.06) {Normalized payoff gain};
  \node at (1.98,-0.43) {Normalized degree of cooperation};
  \draw[black!45,line width=2pt] (0.24,-0.74)--(0.48,-0.74);
  \node[anchor=west] at (0.52,-0.74) {Additional symmetric payoff};
  \draw[black,line width=0.85pt,densely dashed] (2.52,-0.74)--(2.76,-0.74);
  \node[anchor=west] at (2.80,-0.74) {Deviation gain};
\end{tikzpicture}
\caption{Deviation gains and additional symmetric payoffs in the three examples. The degree of cooperation is normalized to zero at the Nash action and one at the efficient action. Both gains are divided by the additional symmetric payoff at the efficient action in each game. In panel (c), the open circle denotes the right-hand limit of the deviation gain, and the filled circle denotes its value at the Nash action.}
\label{fig:cooperation-gains}
\end{figure}

Figure~\ref{fig:cooperation-gains} illustrates why cooperation is possible in the Cournot model but not in the other two examples. In the linear exchange game, reducing cooperation reduces the deviation gain and the additional payoff available as a punishment in the same proportion. Making cooperation smaller therefore does not compensate for the low probability of punishment near the deadline. In the Cournot model, by contrast, the deviation gain is of second order in the reduction from the Nash quantity, whereas the additional payoff is of first order. By reducing the degree of cooperation, players can make the temptation to deviate sufficiently small relative to the payoff they would lose if punished. This allows small cooperative steps near the deadline to support further cooperation at earlier times. Finally, in the counterexample of Proposition~\ref{prop:example}, even arbitrarily small cooperation entails a deviation gain bounded away from zero, as panel (c) shows. The three examples thus distinguish the role of right continuity, which allows the temptation to deviate to become arbitrarily small, from that of FTC, which determines whether cooperation can emerge once this obstacle is removed.

\subsection{Plateaus in optimal revision plans}
\label{sec:plateaus}

Under A5, the deviation gain is continuous at every action in $(\aN,\aS]$. Our generalized characterization allows us to examine the optimal plan when the deviation gain is discontinuous at an intermediate cooperative action. In this case, even if the incentive constraint holds strictly, a further increase in cooperation may violate the constraint. The players can sustain a further increase only when the remaining time is sufficiently long that the prospect of losing the existing degree of cooperation deters the higher deviation gain.

\begin{proposition}\label{prop:plateaus}
Suppose A1--A4 and GFTC hold. For $a\in(\aN,\aS)$, write $d(a+)=\lim_{b\downarrow a,\ b>a}d(b)$. The times at which the optimal plan \eqref{eq:optimalplan} prescribes $a$ are precisely
\begin{equation}\label{eq:plateauinterval}
[\tau(d(a)),\tau(d(a+))]\cap[0,T].
\end{equation}
Thus, if $T\ge\tau(d(a+))$, the plan remains at $a$ for a positive length of time if and only if $d(a+)>d(a)$. The length of this interval is
\begin{equation}\label{eq:plateaulength}
\frac1\lambda\log
\frac{d(a+)+\pi(a)-\pN}{d(a)+\pi(a)-\pN}.
\end{equation}
When this length is positive, the incentive constraint is strict in the interior of the interval.
\end{proposition}
\begin{proof}
By strict increase of $d$ on $[\aN,\aS]$, $q(h)=a$ if and only if $d(a)\le h\le d(a+)$. To see this, if $h$ lies in that interval, $a$ is feasible in \eqref{eq:q}, whereas every $b>a$ in $[\aN,\aS]$ has $d(b)>d(a+)$ by strict monotonicity and the existence of actions strictly between $a$ and $b$. If $h<d(a)$, $a$ is infeasible, and if $h>d(a+)$, some action strictly above $a$ is feasible by the definition of the right-hand limit. Since $\tau(h(t))=t$, this proves \eqref{eq:plateauinterval}. Subtracting the two endpoints and using \eqref{eq:tau} gives
\[
\tau(d(a+))-\tau(d(a))
=\frac1\lambda\int_{d(a)}^{d(a+)}
\frac{dh}{h+\pi(a)-\pN},
\]
which equals \eqref{eq:plateaulength}. At any interior time of the interval, $h(t)>d(a)=d(\bar x(t))$, so \eqref{eq:optimalH} gives a strict incentive constraint.
\end{proof}

Since $d$ is increasing and lower semicontinuous, it is left-continuous on $(\aN,\aS]$. Therefore all discontinuities in the interior of $[\aN,\aS]$ are of the form considered in Proposition~\ref{prop:plateaus}. The length in \eqref{eq:plateaulength} is finite because $d(a)>0$. For a given initial deviation gain $d(a)$, a larger jump in the deviation gain requires a longer interval before cooperation can increase further. For given deviation gains $d(a)$ and $d(a+)$, a larger additional payoff from the existing degree of cooperation shortens that interval, as the loss of that payoff provides a stronger incentive not to deviate. A discontinuity at the Nash action has a different consequence: because $d(\aN)=0$ and $\pi(\aN)-\pN=0$, an upward jump there cannot be overcome in finite time, as shown by the first term in \eqref{eq:decomposition} (or directly by \eqref{eq:tau} under A1--A4).

This observation also explains why Proposition~5 of \citet{KamadaKandori2020} need not hold under A1--A4. Their proposition asserts the existence of an optimal continuous plan with a binding incentive constraint whenever the prescribed action differs from the efficient action. Theorem~\ref{thm:main} establishes the existence of an optimal continuous plan, but Proposition~\ref{prop:plateaus} shows that its incentive constraint need not bind at intermediate cooperative actions. The following example shows that the failure of the binding property is possible under A1--A4.

\begin{proposition}\label{prop:five}
There exists a symmetric game satisfying A1--A4 and a horizon $T=1$ for which no optimal plan is both continuous and incentive-binding whenever its action differs from $\aS$.
\end{proposition}
\begin{proof}
Let $A=\mathbb R$, $\lambda=1$, and define
\begin{equation}\label{eq:otherpayoff}
\pi_1(b,a)=2a+\frac14-
\left(b^2+\frac14\right)
\left[1-\left(a-\frac14\right)_+(b-a)\right]^2,
\qquad z_+=\max\{z,0\}.
\end{equation}
At a symmetric action, the square bracket equals one, so
\[
\pi(a)=\pi_1(a,a)=2a-a^2=1-(a-1)^2.
\]
If $a\le1/4$, the positive part in \eqref{eq:otherpayoff} vanishes and $\pi_1(b,a)=2a-b^2$. Its unique maximizer is $b=0$, with value $2a$. If $a>1/4$, the term subtracted from $2a+1/4$ is nonnegative because $b^2+1/4>0$; it is zero exactly when $1-(a-1/4)(b-a)=0$. Hence the unique best reply is $b=a+1/(a-1/4)$, with value $2a+1/4$. Subtracting $\pi(a)$ from these two maxima gives
\[
d(a)=\begin{cases}a^2,&a\le1/4,\\ a^2+1/4,&a>1/4.\end{cases}
\]
The only zero of $d$ is $a=0$, so $\aN=0$ is the unique symmetric Nash action. The displayed expression for $\pi$ has the unique maximizer $\aS=1$ and is strictly increasing for $a<1$, verifying A1 and A2. The payoff in \eqref{eq:otherpayoff} is continuous, and the best replies just computed attain the maximum for every $a$, as A3 requires. On $[0,1/4]$, $d(a)=a^2$ is strictly increasing; it jumps upward at $1/4$ and then equals the strictly increasing function $a^2+1/4$ on $(1/4,1]$. It is also nondecreasing for $a\ge1$. Thus A4 holds. In particular,
\[
d(1/4)=\frac1{16},\qquad
\lim_{a\downarrow1/4,\ a>1/4}d(a)=\frac5{16}.
\]
This interior jump is compatible with A4, which requires monotonicity rather than continuity. It violates A5, because $d$ is not differentiable at $1/4\in(\aN,\aS]$.

For $0\le h\le1/16$, $q(h)=\sqrt h$ and $\pi(q(h))=2\sqrt h-h$. Thus
\[
\tau(h)=\int_0^h\frac{du}{2\sqrt u}=\sqrt h.
\]
Since the integrand in \eqref{eq:tau} is continuous away from zero, GFTC holds. By Theorem~\ref{thm:main}, the unique continuous optimal plan is $\bar x(t)=t$ for $0\le t\le1/4$. At $a=1/4$, the deviation gain jumps from $1/16$ to $5/16$, while the additional symmetric payoff is $7/16$. By Proposition~\ref{prop:plateaus}, the plan remains at $1/4$ for a further interval of length
\[
\log\frac{5/16+7/16}{1/16+7/16}=\log\frac32.
\]
The interval $[1/4,1/4+\log(3/2)]$ lies in $[0,1]$. Its length is positive and the incentive constraint is strict in its interior, even though $\bar x(t)=1/4<\aS$. By uniqueness among continuous optimal plans, no optimal plan is both continuous and satisfies the binding property asserted in Proposition~5.
\end{proof}

\section{Conclusion}

The finite-time condition of \citet{KamadaKandori2020} is not, by itself, a sufficient condition for cooperation under their A1--A6. An explicit game satisfies those assumptions and FTC but admits only the Nash trigger plan. We establish a generalized finite-time condition under A1--A4 alone and characterize the optimal trigger-strategy equilibrium plan. Under A1--A6, the generalized condition reduces to FTC together with the requirement $\lim_{a\downarrow\aN}d(a)=0$. Right continuity is necessary for the earliest, arbitrarily small cooperative steps to be potentially enforceable near the deadline; FTC further determines whether a nontrivial cooperative path can emerge within finite time. The generalized characterization also shows that, when cooperation is sustainable and the horizon is sufficiently long, a discontinuity of the deviation gain at an intermediate cooperative action gives rise to a temporary plateau in the optimal degree of cooperation. During this period, the degree of cooperation remains constant even as the deviation gain that can be deterred increases with the remaining time. The correction leaves intact the analysis of applications in which continuity of the deviation gain can be verified directly.

\appendix
\section{Lemma 2 and Theorem 1}
\label{app:repairs}

In addition to the problem with Theorem~2 identified in the main text, there are gaps in the proofs of Lemma~2 and Theorem~1 of \citet{KamadaKandori2020}. This appendix provides corrected proofs of these results. We establish Lemma~2 under the original Assumptions~A1--A4 and the existence and characterization of an optimal plan under Assumptions~A1--A5. Both proofs use the generalized characterization developed in Section~\ref{sec:criterion}.

\subsection{A corrected proof of Lemma 2}

We provide a corrected proof of Lemma~2 of \citet{KamadaKandori2020} under the original Assumptions~A1--A4. Lemma~2 justifies restricting attention to equilibrium plans whose actions lie between the Nash and efficient actions. The difficulty in the original proof is that improving a plan pointwise does not necessarily produce an admissible plan. The original definition of $X$ requires the payoff process $\pi\circ x$ to be measurable, but not the action process $x$ itself. Replacing actions outside $[\aN,\aS]$ by the corresponding endpoints may therefore turn a measurable payoff process into a nonmeasurable one.

The generalized characterization in Theorem~\ref{thm:main} avoids this difficulty by constructing a continuous optimal plan that weakly improves every equilibrium plan at every time.

\begin{lemma}\label{lem:two}
Under A1--A4, for every $x\in X^*$ there exists a continuous plan $\hat x\in X^{**}$ with $\pi(\hat x(t))\ge\pi(x(t))$ for every $t$, strictly whenever $x(t)\notin[\aN,\aS]$.
\end{lemma}
\begin{proof}
If GFTC fails, Theorem~\ref{thm:main} implies that the Nash plan is the only equilibrium plan, and the claim is immediate. Otherwise, take $\hat x=\bar x$, the continuous optimal plan in Theorem~\ref{thm:main}. It belongs to $X^{**}$ and weakly improves every equilibrium plan at every time. The comparison in the proof of that theorem,
\[
\pi(x(t))\le\pi(q(H(t)))\le\pi(\bar x(t)),
\]
is strict in its first inequality whenever $x(t)\notin[\aN,\aS]$, by Lemma~\ref{lem:q}. This proves the claim.
\end{proof}

\begin{remark}
The following example demonstrates a gap in the original proof of Lemma~2 of \citet{KamadaKandori2020}. Specifically, even when the original plan is admissible and satisfies every incentive constraint, the pointwise replacement of actions used in their proof may produce a plan that is not admissible. Thus, the original argument does not establish the conclusion of Lemma~2. Let $A=[0,2]$ and $\pi_1(b,a)=2a-b^2$. The unique best reply to any $a$ is $b=0$, so $\pi(a)=2a-a^2$, $d(a)=a^2$, $\aN=0$, and $\aS=1$. Set $\lambda=1$, $T=3$, and choose a nonmeasurable set $E\subset(2,3)$. Define $x(t)=t$ on $[0,1]$, $x(t)=1$ on $(1,2)$, $x(t)=3/2$ on $E$, and $x(t)=1/2$ on $[2,3]\setminus E$. Although $x$ need not be measurable, its payoff process is:
\[
\pi(x(t))=
\begin{cases}
2t-t^2,&0\le t\le1,\\
1,&1<t<2,\\
3/4,&2\le t\le3.
\end{cases}
\]
Indeed, $\pi(3/2)=\pi(1/2)=3/4$, so the nonmeasurable choice on $E$ disappears from $\pi\circ x$. Hence $x\in X$.

We check the incentive constraint at each time. On $[0,1]$,
\[
\int_0^t\pi(x(s))e^{-s}\,ds
=\int_0^t(2s-s^2)e^{-s}\,ds=t^2e^{-t}
=d(x(t))e^{-t},
\]
where the integral identity follows by differentiating $s^2e^{-s}$. Thus the constraint binds there. For $1<t<2$, the same integral equals
\[
e^{-1}+\int_1^t e^{-s}\,ds
=2e^{-1}-e^{-t},
\]
so the incentive bound is $H(t)=2e^{t-1}-1>1=d(x(t))$. For $2\le t\le3$, the payoff process is constantly $3/4$ and
\[
H(t)=e^t\left(2e^{-1}-e^{-2}
+\frac34\int_2^t e^{-s}\,ds\right)
=2e^{t-1}-\frac14e^{t-2}-\frac34
\ge2e-1>\frac94.
\]
The inequality follows because the derivative of the displayed expression is $e^{t-2}(2e-1/4)>0$ for $t\ge2$. Since $d(x(t))$ is either $1/4$ or $9/4$ on this interval, the incentive constraint holds at $t=2$ and thereafter. Thus $x\in X^*$.

If one directly replaces the action $3/2$ by $\aS=1$ on $E$ while leaving the other actions unchanged, the new payoff equals $1$ on $E$ and $3/4$ on $(2,3)\setminus E$. Its restriction to $(2,3)$ is nonmeasurable: the preimage of $(7/8,\infty)$ there is $E$. The new plan therefore does not belong to $X$. The continuous replacement provided by Theorem~\ref{thm:main} avoids this measurability problem.
\end{remark}

\subsection{A corrected proof of Theorem 1}

We establish the existence of an optimal continuous equilibrium plan with a binding incentive constraint whenever the efficient action is not prescribed, and derive the differential equation in Theorem~1 of \citet{KamadaKandori2020}, under their Assumptions~A1--A5. The original proof relies on Proposition~5, which invokes continuity of the deviation gain under A1--A4. As discussed in the introduction, those assumptions do not guarantee continuity, and Proposition~\ref{prop:five} shows that the binding property can fail. Our generalized characterization establishes existence and continuity without A5. We show here that A5 also restores the binding property and the differential equation.

\begin{proposition}\label{prop:one}
Under A1--A5, there exists an optimal trigger-strategy equilibrium plan that is continuous, takes values in $[\aN,\aS]$, and satisfies the binding incentive constraint whenever its action differs from $\aS$. Where its action differs from $\aS$ and $d'$ exists and is nonzero, it satisfies the differential equation $x'=f(x)$.
\end{proposition}
\begin{proof}
By Theorem~\ref{thm:main}, a continuous optimal equilibrium plan exists and takes values in $[\aN,\aS]$. If GFTC fails, the Nash plan is the only equilibrium plan. Its incentive constraint binds identically, and if $d'(\aN)$ exists and is nonzero, both $x'$ and $f(\aN)$ are zero.

Suppose GFTC holds. Then $L=0$, since otherwise $q(h)=\aN$ on $[0,L)$ and the integral in \eqref{eq:GFTC} diverges. By A4 and A5, $d$ is therefore continuous and strictly increasing on $[\aN,\aS]$. Whenever $\bar x(t)<\aS$, the optimal plan \eqref{eq:optimalplan} satisfies $\bar x(t)=d^{-1}(h(t))$, so $d(\bar x(t))=h(t)$. By \eqref{eq:optimalH}, its incentive constraint binds.

At any time with $\bar x(t)\in(\aN,\aS)$, A5 and the inverse function differentiation formula, together with \eqref{eq:hode}, give
\[
\bar x'(t)
=\frac{h'(t)}{d'(\bar x(t))}
=\lambda\frac{d(\bar x(t))+\pi(\bar x(t))-\pN}{d'(\bar x(t))}
=f(\bar x(t)).
\]
Here the derivative at $T$ is understood from the left. By A2, A4, and A5, $f(a)>0$ on $(\aN,\aS)$.

Finally, under GFTC the optimal plan takes the Nash action only at $t=0$. Equation~\eqref{eq:optimalH} and continuity of $\bar x$ imply $h'(0+)=0$. If $d'(\aN)$ exists and is nonzero (using a one-sided derivative at an endpoint of $A$), the inverse of $d$ on $[\aN,\aS]$ has right derivative $1/d'(\aN)$ at zero. Hence $\bar x'(0+)=h'(0+)/d'(\aN)=0=f(\aN)$.
\end{proof}

\section{Why compact restriction need not preserve the game}
\label{sec:compactrestriction}

One might argue that the problem identified in this paper can be resolved simply by imposing compactness of the action space, rather than requiring right continuity of the deviation gain. While compactness indeed guarantees right continuity, it is a stronger assumption than is needed.

Moreover, even if restricting the action space to a compact subset leaves the Nash action, the efficient action, and all symmetric payoffs between them unchanged, it may alter whether cooperation is possible. The reason is that actions outside the cooperative range may still matter as potential deviations. Removing such actions may reduce the deviation gain and thereby make cooperation sustainable even when it was impossible in the original game. The following example illustrates this point: both the original and the restricted games satisfy Assumptions~A1--A6 and right continuity, yet cooperation is possible only in the restricted game.

\begin{example}
\label{ex:compactrestriction}
Let $A=[0,\infty)$ and $\lambda>0$. For $a>0$, put
\[
r(a)=\max\{2/a,\,2a+3\}.
\]
Define the payoff function by $\pi_1(b,0)=-b^2$ and, for $a>0$, by
\begin{equation}\label{eq:compactrestriction-payoff}
\begin{split}
\pi_1(b,a)=2a-\min\bigl\{&
(b-2a)^2,\ b^2+a^2(1-a)_+,\\
& (b-r(a))^2-a\bigr\},
\end{split}
\end{equation}
where $z_+=\max\{z,0\}$. This payoff is continuous, including at $a=0$: as $a\downarrow0$, $r(a)\to\infty$, so the third term inside the minimum tends to infinity locally uniformly in $b$, whereas the first two tend to $b^2$.

At $b=a$, the first term inside the minimum equals $a^2$, the second is at least $a^2$, and the third is strictly larger than $a^2$ because $r(a)-a\ge a+3$. Thus
\[
\pi(a)=2a-a^2.
\]
For $a>0$, the first two terms inside the minimum are nonnegative, while the third has minimum $-a$, attained uniquely at $b=r(a)$. The unique best reply is therefore $r(a)$, and its payoff is $3a$. At $a=0$, the unique best reply is zero. Consequently,
\[
d(a)=a+a^2\qquad(a\ge0).
\]
In particular, $\aN=0$ is the unique symmetric Nash action, $\aS=1$ is the unique efficient symmetric action, and $L=0$. The displayed formulas verify A1--A5: $\pi$ is strictly increasing below $1$, the payoff is continuous with attained maxima, and $d$ is strictly increasing with $d'(a)=1+2a>0$. Moreover,
\[
f(a)=\frac{3\lambda a}{1+2a},
\]
which is Lipschitz on every $[\varepsilon,1]$ as A6 requires. But
\[
\int_0^1\frac{da}{f(a)}
=\frac1{3\lambda}\int_0^1\frac{1+2a}{a}\,da
=\infty.
\]
By Corollary~\ref{cor:criterion}, no cooperation is sustainable for any finite horizon $T>0$.

Now restrict both players' action spaces to $\bar A=[0,2]$, leaving their payoff functions unchanged on $\bar A^2$. The symmetric payoff, Nash payoff, and efficient action are unchanged. Denote the deviation gain of the restricted game by $\bar d$. For $a,b\in[0,2]$ with $a>0$, the third term in \eqref{eq:compactrestriction-payoff} is strictly positive, because
\[
(r(a)-b)^2-a\ge(2a+1)^2-a>0.
\]
The first term attains zero at the feasible action $b=2a$ when $0<a\le1$. For $1\le a\le2$, the second term attains zero at $b=0$. Thus the restricted maximum payoff is $2a$ for every $a\in[0,2]$, including at zero, and
\[
\bar d(a)=a^2.
\]
The only zero of $\bar d$ is zero, so the restricted game has the same unique symmetric Nash action. It also satisfies A1--A5, and its function in A6 is
\[
\bar f(a)=\frac{\lambda(a^2+2a-a^2)}{2a}=\lambda.
\]
Hence A6 holds and the restricted game satisfies FTC:
\[
\int_0^1\frac{da}{\bar f(a)}=\frac1{\lambda}<\infty.
\]
In fact, $x(t)=\min\{\lambda t,1\}$ is a cooperative trigger-strategy equilibrium plan for every $T>0$ by the constructive part of Theorem~\ref{thm:main}.

For $0<a<1/2$, the unrestricted best reply is $r(a)=2/a$, whereas the restricted best reply is uniquely $2a$. Both games satisfy $L=0$, but the restriction changes the order of the deviation gain near the Nash action from linear to quadratic. It thereby reverses the FTC conclusion. In fact, any finite positive upper bound excludes the remote best reply for sufficiently small $a>0$; the particular cutoff of $2$ ensures that the restricted game also satisfies A1--A6 globally.\unskip\nobreak\hfill\ensuremath{\lozenge}
\end{example}

\bibliographystyle{plainnat}
\bibliography{references}
\end{document}